\documentclass[plasma,article,submit,oneauthor]{mdpi}
\firstpage{1}
\pubvolume{1}
\issuenum{1}
\articlenumber{0}
\pubyear{2026}
\copyrightyear{2026}
\datereceived{}
\daterevised{}
\dateaccepted{}
\datepublished{}
\usepackage{bm}

\Title{Velocity Condensation in Rotating Hydrodynamic and Magnetohydrodynamic Turbulence: Magnetic Self-Arrest and Competitive Suppression}
\Author{Alex Lazarian}
\AuthorNames{Alex Lazarian}
\address[1]{Department of Astronomy, University of Wisconsin--Madison, Madison, WI, USA; alazarian@facstaff.wisc.edu}
\corres{Correspondence: alazarian@facstaff.wisc.edu}
\abstract{Rapid rotation and an imposed magnetic field favor quasi-two-dimensional motions and can support inverse kinetic-energy transfer. We compare velocity condensation in rotating hydrodynamics and in nonrotating sub-Alfv\'enic turbulence with the case of an aligned field and rotation. Two distinct rotational crossovers are set by $2\Omega L\sim V_A$ and $2\Omega l_{\mathrm{inj}}\sim V_A$, where $\Omega$ is the rotation rate, $L$ and $l_{\mathrm{inj}}$ are the box and injection scales, and $V_A$ is the Alfv\'en speed. In weak rotation the nonrotating magnetic arrest scale is recovered if the magnetic coherence is nearly unchanged. The intermediate regime is of particular interest because rotation modifies box-scale dynamics while injection-scale waves remain approximately Alfv\'enic. In rapid rotation the fast wave branch becomes predominantly kinetic and the slow branch predominantly magnetic. If slow injection-scale waves set the coherence time of the differential field geometry, the geometrical arrest criterion gives $V_A^2/(2\Omega l_{\mathrm{inj}})$ as a conditional velocity scale for both self-arrest and suppression of slow-associated feeding by a competing circulation. A surviving hydrodynamic-like inverse supply may build a super-Alfv\'enic condensate despite sub-Alfv\'enic injection. We distinguish these possibilities from established results and propose numerical and liquid-metal tests without developing a new theory of magnetic-field wandering in rapid rotation.}
\begin{document}

\section{Introduction}
\label{sec:intro}
Inverse kinetic-energy transfer can generate a velocity condensate when energy injected into a turbulent fluid at a smaller scale accumulates at the largest available scale. In two-dimensional (2D) incompressible hydrodynamics, simultaneous conservation of energy and enstrophy favors an inverse energy cascade \citep{Kraichnan1967}. Rapid rotation and strong magnetic fields can both promote quasi-two-dimensional (Q2D) motions in an otherwise three-dimensional (3D) system. The formation and saturation mechanisms of the corresponding condensates need not be the same.

Smith and Waleffe \citep{SmithWaleffe1999} demonstrated inverse transfer in rotating turbulence. Chen et al. \citep{ChenEtAl2005} analyzed resonant interactions and the approach of axis-independent horizontal flow to 2D hydrodynamics. See also the review by \citet{GodeferdMoisy2015}. Studies of rotating turbulence establish selective anticyclonic destabilization when the relative vorticity competes with the imposed rotation, as well as coexistence of vortices of both signs at stronger rotation \citep{BartelloEtAl1994,Alexakis2015,SeshasayananAlexakis2018}.

Strong-guide-field MHD simulations also exhibit inverse kinetic transfer \citep{Alexakis2011}. Our companion numerical study \citep{ChoLazarian2026} demonstrates inverse kinetic transfer in periodically driven weak MHD turbulence and its dependence on the forcing and box scales. Our companion theory \citep{LazarianCho2026}, hereafter LC26, attributes condensation in periodic sub-Alfv\'enic turbulence to survival of a quasi-two-dimensional kinetic population against forward MHD transfer. Both papers are accepted for publication in the \textit{Astrophysical Journal} (ApJ). Growing condensate shear modifies the relative magnetic-field directions at the injection and box scales and reduces feeding. The scale ratio determines the survival of this population and enters the natural angular dispersion. The nominal magnetic self-arrest velocity is of order the Alfv\'en speed for a cubic periodic domain. Unlike the imposed rotation axis, the local magnetic direction is dynamical and depends on scale.

The theory of aligned rotating MHD distinguishes inertial and magnetostrophic wave turbulence \citep{Galtier2014}. Simulations support coexistence of the two wave branches and, at stronger nonlinearity, of waves and vortical motions \citep{BellNazarenko2019}. Forced simulations also exhibit a polarization-dependent inverse transfer of magnetic energy associated with hybrid helicity \citep{MenuEtAl2019}, distinct from kinetic condensation.

We first consider rotating hydrodynamics (Section~\ref{sec:hydro}) and the nonrotating magnetic case (Section~\ref{sec:magnetic}). Our main question is whether an aligned magnetic field changes competition between inverse kinetic transfer channels before hydrodynamic rotational instability (Sections~\ref{sec:joint} and \ref{sec:competitive}). We discuss the resulting saturation regimes, turbulence scalings and experimental tests in Section~\ref{sec:discussion}. The study concerns mechanically driven incompressible turbulence with an imposed field. We emphasize the weak and intermediate rotational regimes, where the nonrotating magnetic theory can serve as a starting point. In rapid rotation we discuss conditional estimates rather than predict the magnetic-field wandering or inverse-transfer efficiencies from first principles. We discuss possible implications for dynamo saturation in Section~\ref{sec:dynamo}, without solving the dynamo problem.

\section{Velocity Condensation in Rotating Hydrodynamic Turbulence}
\label{sec:hydro}
\subsection{Planar motions and competing cascades}
Consider a cubic periodic domain of side $L$ with mechanical driving at $l_{\mathrm{inj}}<L$. The nominal injection wavenumber is $k_{\mathrm{inj}}\sim l_{\mathrm{inj}}^{-1}$ (factors of $2\pi$ suppressed in scale estimates). Define
\begin{equation}
N=\frac{L}{l_{\mathrm{inj}}}>1,\qquad
\mathrm{Ro}=\frac{v_{\mathrm{inj}}}{2\Omega l_{\mathrm{inj}}},
\label{eq:definitions}
\end{equation}
where $v_{\mathrm{inj}}$ is the rms injection-scale velocity, including planar and finite-parallel motions but excluding the condensate. For the competing wave population with nonzero parallel wavenumber and rms velocity $v_{\mathrm w}$, let $\mathrm{Ro}_{\mathrm w}=v_{\mathrm w}/(2\Omega l_{\mathrm{inj}})$. The two Rossby numbers can differ when the wave population is small.

The incompressible Navier--Stokes equations in a rotating frame are
\begin{equation}
\partial_t\bm u+\bm u\cdot\nabla\bm u+2\bm\Omega\times\bm u
=-\nabla P+\nu\nabla^2\bm u+\bm f,\quad \nabla\cdot\bm u=0,
\end{equation}
where $\nu$ is kinematic viscosity, $P$ is the pressure per unit mass including the centrifugal potential, and $\bm f$ is the mechanical force per unit mass. We use $\bm u$ for the velocity field, $v$ for characteristic turbulent speeds, and $V_c$ for the rms condensate speed in the rotating frame (the stationary frame when $\Omega=0$). For $\bm\Omega=\Omega\hat{\bm z}$ with $\Omega>0$, the magnitude of the inertial-wave frequency is
\begin{equation}
\omega_I=2\Omega\frac{|k_\parallel|}{k},
\qquad k_\parallel=k_z,\quad k=|\bm k|.
\label{eq:inertial}
\end{equation}
Here and below, Fourier wavenumbers are defined in the global frame of the imposed axis. Local magnetic-field directions are indicated explicitly.
For an axis-independent horizontal incompressible velocity $\bm u_\perp=\hat{\bm z}\times\nabla_\perp\psi$, the Coriolis force can be absorbed into the pressure gradient. The isolated horizontal flow with $k_\parallel=0$ therefore obeys the 2D hydrodynamic equations. Its axis-independent vertical velocity, if present, is passively advected and need not exhibit the horizontal inverse energy cascade \citep{ChenEtAl2005}.

Periodicity provides the largest scale of accumulation, but the planar sector must first be supplied and survive competition with propagating waves. In an approximately isotropic discrete Fourier forcing shell, the fraction of forced wavevectors in the $k_\parallel=0$ plane is of order $1/N$ for $N\gg1$, with a coefficient depending on the mask and polarization. This is not a universal fraction of injected power. Removing the exact zero harmonic from the forcing eliminates its direct supply. Nonlinear transfer from waves can populate it at finite Rossby number, but exact resonant wave interactions do not generally supply the autonomous horizontal planar dynamics at leading order in the rapid-rotation limit \citep{ChenEtAl2005,Galtier2003}. Stronger rotation can therefore improve isolation of the planar population while reducing one source of energy for it.

\subsection{Two finite-box transitions}
The first nonzero parallel harmonic at the injection scale has inertial-wave frequency
\begin{equation}
\omega_{I,1}\sim\frac{2\Omega}{N}.
\label{eq:first}
\end{equation}
For typical weakly interacting inertial waves with $k_\parallel\sim k_{\mathrm{inj}}$, the weak-turbulence transfer rate is estimated as
\begin{equation}
\gamma_{\mathrm w}\sim\frac{(v_{\mathrm w}/l_{\mathrm{inj}})^2}{2\Omega}
=2\Omega \mathrm{Ro}_{\mathrm w}^2,\qquad
\frac{\gamma_{\mathrm w}}{\omega_{I,1}}\sim N \mathrm{Ro}_{\mathrm w}^2 .
\label{eq:overlap}
\end{equation}
A small ratio suggests weak coupling between planar motions and the nearest modes that vary along the rotation axis. This estimate uses a typical weak-wave cascade rate. The rate near the planar modes can differ.

Independently, let $\tau_{\mathrm{drive}}$ be the forcing correlation time. For a force smooth in time, direct excitation of finite-parallel injection-scale modes is weak when
\begin{equation}
\omega_{I,1}\tau_{\mathrm{drive}}\sim\frac{q_{\mathrm{drive}}}{N \mathrm{Ro}}\gg1,\qquad
q_{\mathrm{drive}}=\frac{\tau_{\mathrm{drive}}v_{\mathrm{inj}}}{l_{\mathrm{inj}}}.
\label{eq:forcing}
\end{equation}
White-in-time forcing has no such frequency cutoff. For $q_{\mathrm{drive}}\sim1$ and $\mathrm{Ro}_{\mathrm w}\simeq \mathrm{Ro}$, the nominal crossovers are
\begin{equation}
\mathrm{Ro}\sim N^{-1/2}\quad\text{(nonlinear coupling)},\qquad
\mathrm{Ro}\sim N^{-1}\quad\text{(temporal forcing)}.
\label{eq:hydrotransition}
\end{equation}
Between them, planar motions can be better isolated while waves survive. These are finite-box estimates for a supplied inverse cascade, not universal onset or saturation laws.

\subsection{Rotational limitation and preferred circulation}
A growing hydrodynamic condensate can itself generate 3D disturbances when its strain and vorticity compete with the imposed rotation. The box-scale shear of a condensate with characteristic speed $V_c$ is $S_c\sim V_c/L$. This gives the characteristic rotational limitation scale
\begin{equation}
V_{c,\Omega}\sim2\Omega L .
\label{eq:rot_sat}
\end{equation}
The sign of its vorticity matters. In a locally solid-body vortex core with axial vorticity $\zeta_c$, the absolute vorticity is
\begin{equation}
2\Omega_{\mathrm{eff}}=2\Omega+\zeta_c,\qquad
\mathrm{Ro}_{\mathrm c}=\frac{\zeta_c}{2\Omega}.
\label{eq:localomega}
\end{equation}
Here $\zeta_c=\hat{\bm z}\cdot(\nabla\times\bm u_c)$ is the relative vorticity of the condensate velocity field $\bm u_c$. Cyclonic circulation increases the local absolute vorticity and can enhance isolation. Anticyclonic circulation reduces it and can become susceptible to 3D disturbances near $\mathrm{Ro}_{\mathrm c}\sim-1$. More general vortex profiles require the full velocity-gradient tensor for stability analysis. Figure 11 of \citet{SeshasayananAlexakis2018} shows both vorticity signs in a viscously limited condensate. In their rotationally limited regime a strong cyclone persists while the anticyclonic region develops 3D disturbances. The volume integral of relative vorticity in a periodic box is zero, so preferential cyclonic circulation must coexist with compensating anticyclonic vorticity, potentially spread through finer structures. This is not necessarily a merger of vortices.

If the inverse supply continues but 3D disturbances remain ineffective, viscosity can instead limit the condensate. For inverse kinetic power per unit mass $\varepsilon_{\mathrm{inv}}$,
\begin{equation}
\nu V_c^2/L^2\sim\varepsilon_{\mathrm{inv}},\qquad
V_{c,\nu}\sim L\left(\frac{\varepsilon_{\mathrm{inv}}}{\nu}\right)^{1/2}.
\label{eq:viscous}
\end{equation}
A large-scale linear drag $\gamma_d$ gives $V_{c,d}\sim(\varepsilon_{\mathrm{inv}}/\gamma_d)^{1/2}$. If saturation occurs at $|\mathrm{Ro}_{\mathrm c}|\ll1$, rotational breakdown need not be reached and the circulation asymmetry can be weak. The rotating and viscous condensates reported in Ref.~\citep{SeshasayananAlexakis2018} were obtained with axis-independent forcing. They establish distinct saturation regimes, not direct verification of the isotropic-forcing estimates in Equation~\eqref{eq:hydrotransition}.

\section{Magnetic Condensation and Geometrical Self-Arrest}
\label{sec:magnetic}
We summarize the numerical and theoretical results of Refs.~\citep{ChoLazarian2026,LazarianCho2026}. Magnetic perturbations are expressed in velocity units, $\bm b=\delta\bm B/(4\pi\rho)^{1/2}$, and $V_A=B_0/(4\pi\rho)^{1/2}$, where $\rho$ is the constant density and $B_0$ the imposed field magnitude. Define the injection-scale Alfv\'enic Mach number $M_A=v_{\mathrm{inj}}/V_A$ and its wave-population counterpart $M_{A,\mathrm w}=v_{\mathrm w}/V_A$. The latter corresponds to the injection-scale three-dimensional Mach number denoted by $M_A$ in LC26. Neither includes the condensate.

\subsection{Finite-box survival}
With the imposed field defining the global parallel axis, at nonzero $k_\parallel$ the Alfv\'en frequency is $\omega_A=V_A|k_\parallel|$. For isotropic injection and weak balanced waves, the oscillation and cumulative cascade lengths estimated in Ref.~\citep{LazarianCho2026} are
\begin{equation}
L_{\mathrm{osc}}\sim\frac{l_{\mathrm{inj}}}{M_{A,\mathrm w}},\qquad
L_{\mathrm{cas}}\sim\frac{l_{\mathrm{inj}}}{M_{A,\mathrm w}^2}.
\label{eq:mhdlengths}
\end{equation}
They are the distances corresponding to Alfv\'enic propagation during one nonlinear turnover and the weak-cascade time, respectively. They do not imply wave escape through periodic boundaries. The finite-box mode geometry favors survival of the Q2D kinetic supply when $L/L_{\mathrm{cas}}\sim NM_{A,\mathrm w}^2\ll1$. For $L<L_{\mathrm{osc}}$ the supply is predominantly nonpropagating. In the intermediate range $L_{\mathrm{osc}}<L<L_{\mathrm{cas}}$, sufficiently phase-coherent oscillating motions may supplement it. At $L\gtrsim L_{\mathrm{cas}}$, competition with the ordinary MHD cascade becomes increasingly important. The nominal Mach numbers at these crossovers are $N^{-1}$ and $N^{-1/2}$, respectively.

\subsection{Magnetic self-arrest}
Motions Q2D with respect to the injection-scale local magnetic field need not be Q2D with respect to the box-scale field. The nonrotating, velocity-driven sub-Alfv\'enic theory \citep{LazarianCho2026} estimates the natural rms dispersion of the relative magnetic-field directions to be
\begin{equation}
\sigma_{\theta,0}\sim
M_{A,\mathrm w}^2\left(1-\frac{l_{\mathrm{inj}}}L\right)^{1/2}.
\label{eq:angle}
\end{equation}
This measures differential field wandering, excluding a common tilt of both local frames. For a condensate approximately invariant along the box-scale local field, its shear projected along the injection-scale local field is of order $\sigma_{\theta,0}V_c/L$. Over the characteristic Alfv\'enic communication time $L/V_A$, the shear-induced angular displacement is estimated as
\begin{equation}
\delta\theta_c\sim\sigma_{\theta,0}\frac{V_c}{V_A}.
\label{eq:displacement}
\end{equation}
The proposed feeding-reduction threshold is $\delta\theta_c\sim\sigma_{\theta,0}$. The factor $(1-l_{\mathrm{inj}}/L)^{1/2}$ appears in both angles and cancels in their ratio at this level of approximation. For a cubic box this gives the characteristic threshold
\begin{equation}
V_{c,B}\sim V_A .
\label{eq:mhdarrest}
\end{equation}
The estimate requires distinct injection and box scales. The ratio $N$ controls supply survival, even though it cancels from the leading threshold. Self-arrest means reduced feeding, not necessarily dissipation of stored condensate energy. In LC26, turbulent reconnection facilitates the redirection of incoming motions into the forward MHD cascade. This differs from rotational breakdown, which can return stored condensate energy to 3D turbulence. Even when the geometrical threshold is well defined, the realized amplitude depends on the balance of the reduced inverse power and the losses.

The numerical results of Ref.~\citep{ChoLazarian2026} support the predominantly kinetic nature of the MHD condensate. Box-scale kinetic excess is concentrated in global $k_\parallel=0$ modes. In one condensate-bearing sequence (dimensionless forcing wavenumber $k_f\simeq3.3$ in the convention of Ref.~\citep{ChoLazarian2026}), the ratio $V_c/V_A$ inferred in Ref.~\citep{LazarianCho2026} from the kinetic--magnetic energy separation is about $0.5$ and varies by only around $10$--$20\%$ across the sequence. This inference assumes approximate Alfv\'enic balance of the 3D component. Removing the exact globally nonpropagating velocity modes from the forcing suppresses condensation for the tested forcing mask \citep{ChoLazarian2026}.

\section{Combined Rotation and an Aligned Magnetic Field}
\label{sec:joint}
\subsection{Fast and slow waves}
Consider $\bm B_0=B_0\hat{\bm z}$ and $\bm\Omega=\Omega\hat{\bm z}$. In the ideal, linear, incompressible approximation, with $P$ now including magnetic pressure,
\begin{align}
\partial_t\bm u+2\bm\Omega\times\bm u&=-\nabla P+V_A\partial_z\bm b,\\
\partial_t\bm b&=V_A\partial_z\bm u,\qquad \nabla\cdot\bm u=\nabla\cdot\bm b=0.
\end{align}
For motions with $k_\parallel\ne0$, the Alfv\'en frequency is $\omega_A=V_A|k_\parallel|$ and the inertial frequency is given by Equation~\eqref{eq:inertial}. The positive frequency magnitudes of the fast ($\mathrm f$) and slow ($\mathrm s$) branches are \citep{Galtier2014}
\begin{equation}
\omega_{\mathrm{f,s}}=\frac{\sqrt{\omega_I^2+4\omega_A^2}\pm\omega_I}{2},\qquad
\frac{b_{\mathrm{f,s}}}{u_{\mathrm{f,s}}}=\frac{\omega_A}{\omega_{\mathrm{f,s}}}.
\label{eq:MC}
\end{equation}
The upper and lower signs refer to the fast and slow waves, respectively. The nonnegative amplitudes $u_{\mathrm{f,s}}$ and $b_{\mathrm{f,s}}$ refer to the velocity and magnetic fluctuations of each wave branch, with both expressed in velocity units. Rotation splits the two circular polarizations of an Alfv\'en wave. There is no separate third Alfv\'enic branch: at weak rotation or sufficiently small scales both branches are approximately Alfv\'enic, with comparable magnetic and kinetic energies. Their frequency separation is $\omega_I$, so even small rotational corrections can affect weak-wave interactions if this separation exceeds the nonlinear frequency broadening. For rapid rotation, $\omega_I\gg\omega_A$, the frequencies are
\begin{equation}
\omega_{\mathrm{f}}\simeq\omega_I,\qquad \omega_{\mathrm{s}}\simeq\frac{\omega_A^2}{\omega_I}.
\label{eq:branchlimit}
\end{equation}
The fast branch becomes an almost hydrodynamic inertial wave. The slow branch becomes magnetostrophic, meaning that the magnetic tension and Coriolis forces nearly balance. Its magnetic energy greatly exceeds its kinetic energy. Define the scale-dependent Lehnert number and the corresponding transition length,
\begin{equation}
\mathrm{Le}(k)=\frac{\omega_A}{\omega_I}=\frac{kV_A}{2\Omega},\qquad
l_\Omega^B=\frac{V_A}{2\Omega}.
\label{eq:le}
\end{equation}
Then $b_{\mathrm{f}}/u_{\mathrm{f}}\sim\mathrm{Le}$ and $u_{\mathrm{s}}/b_{\mathrm{s}}\sim\mathrm{Le}$ for $\mathrm{Le}\ll1$. Thus the magnetic energy fraction of a fast wave and the kinetic energy fraction of a slow wave are each of order $\mathrm{Le}^2$. A velocity force couples more directly to the fast branch in this limit, but the relative amount of energy in the two branches also depends on forcing and nonlinear transfer. In particular, a small velocity response of the slow branch does not imply a small magnetic perturbation.

In the weak-wave simulation of \citet{BellNazarenko2019}, Figures 8 and 9 show both branches. Their Appendix gives conditions for asymptotic decoupling at small Lehnert number when characteristic wavenumbers and energy densities are comparable. At sufficiently different parallel wavenumbers, transfer between the branches can be important. Their strongly nonlinear simulation also shows a low-frequency vortical component. Vorticity magnitude in their Figure 5 does not distinguish opposite signs of axial vorticity. Thus coexistence of the waves does not establish a corresponding pair of oppositely rotating condensates.

Axis-independent modes ($k_\parallel=0$) have zero linear frequency for both restoring forces and no distinct fast or slow wave polarization. If they contain no horizontal magnetic perturbations, their isolated horizontal velocity obeys 2D hydrodynamics. Magnetic fluctuations and coupling to finite-parallel modes can modify this dynamics.

\subsection{Two scales for the action of rotation}
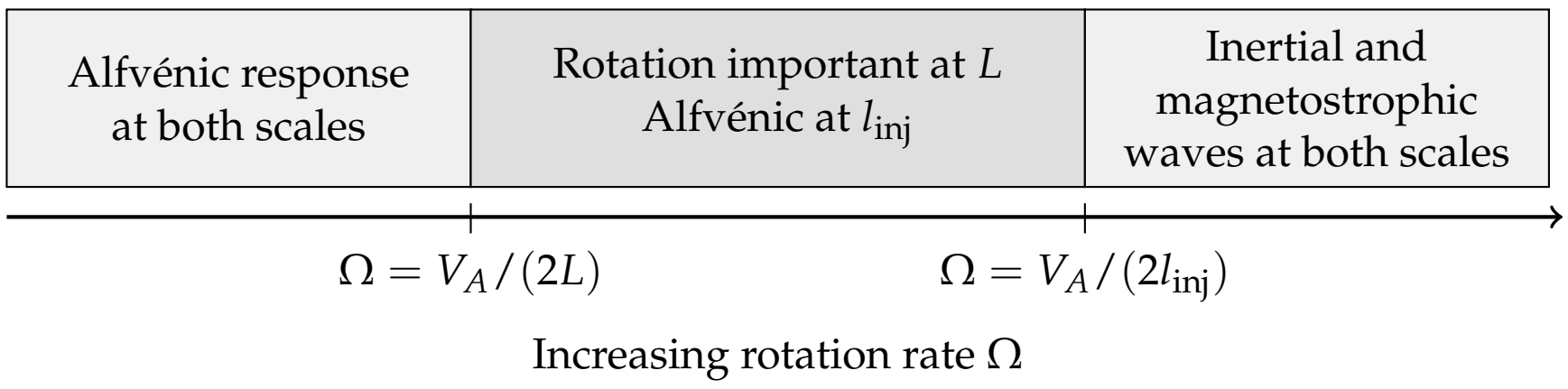
\begin{figure}[htbp]
\centering
\begin{tikzpicture}[x=1cm,y=1cm,font=\small]
\draw[fill=gray!12] (0,0) rectangle (3.4,1.30);
\draw[fill=gray!25] (3.4,0) rectangle (7.9,1.30);
\draw[fill=gray!12] (7.9,0) rectangle (11.3,1.30);
\node[align=center] at (1.7,.65) {Alfv\'enic response\\at both scales};
\node[align=center] at (5.65,.65) {Rotation important at $L$\\Alfv\'enic at $l_{\mathrm{inj}}$};
\node[align=center] at (9.6,.65) {Inertial and\\magnetostrophic\\waves at both scales};
\draw[->,thick] (0,-.22)--(11.4,-.22);
\draw (3.4,-.12)--(3.4,-.34);
\draw (7.9,-.12)--(7.9,-.34);
\node[below] at (3.4,-.34) {$\Omega=V_A/(2L)$};
\node[below] at (7.9,-.34) {$\Omega=V_A/(2l_{\mathrm{inj}})$};
\node[below] at (5.65,-.98) {Increasing rotation rate $\Omega$};
\end{tikzpicture}
\caption{Characteristic regime boundaries for aligned rotation and a mean magnetic field in a cubic periodic box. They are separated by the factor $N=L/l_{\mathrm{inj}}$. The first boundary concerns box-scale disturbances, and the second concerns injection-scale waves. Neither by itself marks the onset of the inverse cascade. The boundaries are schematic, not to scale.}
\label{fig:regimes}
\end{figure}

For finite-parallel box-scale disturbances with $k\sim L^{-1}$, rotation becomes important relative to the imposed field when
\begin{equation}
2\Omega L\gtrsim V_A\quad\text{or}\quad \mathrm{Ro}\lesssim NM_A.
\label{eq:condcriterion}
\end{equation}
Consider also the first nonzero parallel Fourier harmonic of the injection-scale motions. With $k_\parallel\sim L^{-1}$ and $k_\perp\sim l_{\mathrm{inj}}^{-1}$,
\begin{equation}
\omega_{A,1}\sim\frac{V_A}{L},\qquad \omega_{I,1}\sim\frac{2\Omega l_{\mathrm{inj}}}{L}.
\label{eq:frequencies}
\end{equation}
Their ratio does not depend on the parallel wavenumber. Injection-scale waves change from Alfv\'enic to predominantly inertial or magnetostrophic when
\begin{equation}
2\Omega l_{\mathrm{inj}}\gtrsim V_A\quad\text{or}\quad \mathrm{Ro}\lesssim M_A.
\label{eq:feedcriterion}
\end{equation}
These crossovers define three regimes (Figure~\ref{fig:regimes}). For $2\Omega L\ll V_A$ both scales are approximately Alfv\'enic. For $2\Omega l_{\mathrm{inj}}\ll V_A\ll2\Omega L$ (equivalently $M_A\ll\mathrm{Ro}\ll NM_A$), rotation changes box-scale dynamics while injection-scale waves remain approximately Alfv\'enic. Finally, for $V_A\ll2\Omega l_{\mathrm{inj}}$, both scales lie in the rotational wave regime. A broad intermediate range requires $N\gg1$. These are linear wave orderings for finite-parallel modes, not sufficient conditions for inverse transfer or magnetic arrest.

\subsection{Weak rotation: recovery of the nonrotating condensate}
\label{sec:weakrotation}
Define $V_r=\Omega L$ as the rotational speed associated with the box scale. When $2V_r\ll V_A$, rotation is a perturbation to Alfv\'enic propagation at both box and injection scales. We therefore expect a regime close to the nonrotating LC26 theory, provided the finite-box survival condition of Section~\ref{sec:magnetic} is satisfied and rotation does not substantially reorganize the magnetic geometry or nonlinear transfer. The hydrodynamic breakdown scale $2\Omega L$ is not an independent upper bound on the magnetically controlled condensate in this limit. Its derivation presumes hydrodynamic instability, whereas magnetic tension can modify the finite-parallel disturbances responsible for breakdown.

For the first finite parallel harmonic, let $l\sim k^{-1}$ be the characteristic scale of the waves that control magnetic coherence. The weak-rotation expansion of Equation~\eqref{eq:MC}, with $|k_\parallel|\sim L^{-1}$, gives
\begin{equation}
L\omega_{\mathrm{f,s}}\simeq V_A\pm\Omega l
+\frac{(\Omega l)^2}{2V_A}.
\label{eq:weakrot_arrest}
\end{equation}
If the respective inverse frequencies set the coherence times and the LC26 shear criterion remains applicable, one may identify $V_{c,B}^{\mathrm{f,s}}\sim L\omega_{\mathrm{f,s}}$ as the corresponding characteristic feedback velocities in the rotating frame. Here the superscripts denote the wave population controlling the field geometry, not eigenmodes of the planar condensate. The first-order corrections are $\pm V_r/N$ for injection-scale coherence and $\pm V_r$ for box-scale coherence. Both estimates recover the LC26 characteristic amplitude, rather than the much smaller slow-branch arrest velocity of rapid rotation. The actual nonrotating amplitude need not equal $V_A$ exactly.

In a laboratory container, the velocity relative to the rotating vessel differs from that in the stationary laboratory by $\bm\Omega\times\bm r$, where $\bm r$ is the position relative to the rotation axis. Suppose, as a hypothesis, that the fast-associated circulation is prograde and the slow-associated one retrograde. For azimuthal velocities at a characteristic radius taken to be $L$ in this illustrative laboratory estimate, their laboratory-frame speed magnitudes would then be
\begin{equation}
V_{\mathrm{lab,f}}\simeq V_{c,B}^{\mathrm{f}}+V_r,\qquad
V_{\mathrm{lab,s}}\simeq V_{c,B}^{\mathrm{s}}-V_r,
\label{eq:weakrot_lab}
\end{equation}
where the second expression assumes $V_{c,B}^{\mathrm{s}}>V_r$. For example, if injection-scale waves primarily control the fast-associated feeding ($N\gg1$), but box-scale waves control the slow-associated feeding, one obtains $V_{\mathrm{lab,f}}\simeq V_A+V_r$ and $V_{\mathrm{lab,s}}\simeq V_A-2V_r$ to leading order in $V_r/V_A$ and $1/N$. If both coherences are set at the injection scale, the corrections are instead $\pm(1+1/N)V_r$. If both are set at the box scale, the corrections are $\pm2V_r$. These examples illustrate a possible laboratory asymmetry, not a universal difference in arrest amplitudes. The rigid rotation itself generates no differential strain and must not be counted in the magnetic arrest criterion. Moreover, wave polarization alone does not determine circulation sign.

At weak rotation each branch has comparable kinetic and magnetic energy. Broadband mechanical forcing can excite them with comparable power, so the preferential direct kinetic excitation estimated below for rapid rotation is absent. Competitive magnetic feedback can occur near $V_A$, but there is no parametrically lower threshold for suppressing the slow-associated supply. This makes coexistence of comparably strong circulations plausible if their inverse supplies remain distinct and mutual disruption is weak. However, the weak interaction of inertial and magnetostrophic waves discussed by \citet{Galtier2014,BellNazarenko2019} pertains to rapid rotation, not to the Alfv\'enic limit. In the zero-rotation limit, the usual interactions of counterpropagating Alfv\'enic disturbances are recovered \citep{GaltierEtAl2000}. At finite rotation a small frequency splitting can still modify weak-wave transfer, as discussed below. In particular, coexistence of opposite planar vortices is not established by wave coexistence. A test of this regime should compare their signed vorticity, separate inverse fluxes where possible, and magnetic coherence with the nonrotating LC26 case.

\subsection{Intermediate rotation: Alfv\'enic injection and rotational box-scale dynamics}
\label{sec:intermediate}
When
\begin{equation}
2\Omega l_{\mathrm{inj}}\ll V_A\ll2\Omega L,
\label{eq:intermediate}
\end{equation}
the scale $l_\Omega^B$ lies between the injection and box scales. Finite-parallel waves at and below injection remain approximately Alfv\'enic, whereas rotation strongly changes finite-parallel disturbances near the box scale. This regime is particularly interesting because the LC26 injection-scale dynamics can remain a useful approximation while the large-scale velocity responds to rotation.

If the feeding geometry is controlled by the approximately Alfv\'enic fluctuations at injection and the LC26 coherence estimate remains valid, $\tau_B\sim L/V_A$, the characteristic magnetic feedback velocity is still of order $V_A$. The original finite-box survival condition $NM_{A,\mathrm w}^2\ll1$ is a useful reference, but the inverse power and large-scale losses can change. The hydrodynamic breakdown scale $2\Omega L$ exceeds $V_A$, permitting a rotation-dominated circulation to exceed the magnetic velocity scale if enough inverse power survives. These comparisons do not assign a universal saturation amplitude.

Alfv\'enic dispersion alone does not guarantee LC26 weak-transfer dynamics. For typical isotropic injection-scale waves the frequency splitting is of order $2\Omega$, and the LC26 weak-cascade rate is of order $V_A M_{A,\mathrm w}^2/l_{\mathrm{inj}}$. In the intermediate regime $2\Omega l_{\mathrm{inj}}/V_A\gg1/N$, while LC26 finite-box survival requires $M_{A,\mathrm w}^2\ll1/N$. Thus the splitting exceeds the nominal weak-cascade rate if both orderings hold. This comparison suggests possible changes in weak-wave interactions, not necessarily suppression of inverse transfer.

Approximately Alfv\'enic injection also does not ensure that the differential magnetic geometry is unchanged. Slow magnetic fluctuations at scales above $l_\Omega^B$, or a changing box-scale field, may control that geometry. In that case LC26 does not specify the magnetic coherence time. Distinguishing these alternatives requires measurements of the relative injection- and box-scale field directions and their coherence in rotating simulations. We do not assume that the entire magnetic spectrum remains Alfv\'enic.

\subsection{Isotropic and selective driving}
\label{sec:branch_forcing}
For finite-parallel waves a velocity force projects more strongly onto the fast branch at rapid rotation. The exactly planar forced component is not included in this partition. Define $\mathrm{Le}_{\mathrm{inj}}=V_A/(2\Omega l_{\mathrm{inj}})=\mathrm{Ro}/M_A$. For isotropic, white-in-time velocity forcing with equal power in the two velocity polarizations, direct energy input into an energy-normalized wave is proportional to the squared velocity part of that wave. Equation~\eqref{eq:MC} then gives
\begin{equation}
\frac{\varepsilon_{\mathrm{drive,s}}}{\varepsilon_{\mathrm{drive,f}}}\sim \mathrm{Le}_{\mathrm{inj}}^2 \qquad (\mathrm{Le}_{\mathrm{inj}}\ll1).
\label{eq:branch_injection}
\end{equation}
These are input powers per unit mass, not inverse kinetic fluxes. In the weak-rotation limit the direct inputs are comparable. Spatial isotropy alone is insufficient to infer this partition: a force with temporal power concentrated near the slow frequency can preferentially excite that branch. In the weakly damped limit, comparable direct inputs require a ratio of forcing spectral powers at the slow and fast frequencies of order $\mathrm{Le}_{\mathrm{inj}}^{-2}$.

As an illustration, if direct forcing dominates and $T_{\mathrm{f}},T_{\mathrm{s}}$ are the energy retention times of the branches, their total wave energy ratio is of order $\mathrm{Le}_{\mathrm{inj}}^2 T_{\mathrm{s}}/T_{\mathrm{f}}$. Their rms amplitude ratios are
\begin{equation}
\frac{u_{\mathrm{s}}}{u_{\mathrm{f}}}\sim \mathrm{Le}_{\mathrm{inj}}^2\left(\frac{T_{\mathrm{s}}}{T_{\mathrm{f}}}\right)^{1/2},\qquad
\frac{b_{\mathrm{s}}^2}{b_{\mathrm{f}}^2}\sim\frac{T_{\mathrm{s}}}{T_{\mathrm{f}}}.
\label{eq:branch_drive_amplitudes}
\end{equation}
The retention times refer to energy loss or transfer out of the driven wave populations, not to inverse wave frequencies. Nonlinear transfer may alter these estimates. Even for a weak slow-branch velocity response its magnetic fluctuations may be important.

Selective helical mechanical forcing matched to the slow frequency and polarization can therefore test slow-branch self-arrest independently. The polarization-dependent forcing of \citet{MenuEtAl2019} provides a precedent. Counter-rotating vortex driving is another test, but eddy circulation and wave polarization are different. For a wave propagating along the rotation axis, with $u_x+i u_y\propto\exp(-i\omega t)$, the signed frequencies are $\Omega\pm\sqrt{\Omega^2+\omega_A^2}$. The fast velocity perturbation rotates against the imposed rotation in the rotating frame, whereas the slow one rotates in the other sense. This is the motion at a fixed position, not the sign of the axial vorticity of a planar eddy.

\subsection{Rapid rotation: conditional branch-dependent arrest}
Let $\sigma_{\theta,\Omega}$ be the natural rms dispersion of relative field directions at the injection and box scales in rotating MHD before appreciable condensate growth. Let $\tau_B$ denote the effective coherence time for shear-induced distortion of that differential geometry, not the energy retention time. Assuming the condensate is approximately invariant along the box-scale local magnetic field, application of the projected-shear argument of Section~\ref{sec:magnetic} gives
\begin{equation}
\delta\theta_c\sim\sigma_{\theta,\Omega}\frac{V_c\tau_B}{L}.
\label{eq:rot_angle}
\end{equation}
\begin{equation}
V_{c,B}\sim\frac{L}{\tau_B}.
\label{eq:coh_arrest}
\end{equation}
The second expression assumes that feeding is reduced when the angular change reaches the natural dispersion. It is a conditional extension of LC26: it requires a finite differential geometry, a projected shear proportional to its rms angular dispersion, and an inverse supply sensitive to that distortion. Approximate invariance along the local box-scale field does not follow from invariance along the imposed rotation axis. If the two directions differ appreciably, the shear projection must be measured rather than assumed. The natural angular dispersion cancels under these assumptions, so there is no need to impose the nonrotating dispersion in Equation~\eqref{eq:angle}. In rapid rotation, the magnetic spectrum and scale dependence of field wandering can differ from LC26. We do not calculate them here. The threshold falls below $V_A$ only if the effective coherence exceeds $L/V_A$.

\paragraph{Slow magnetic branch.} In rapid rotation, projected Coriolis and magnetic tension forces nearly balance, giving $u_{\mathrm{s}}\sim kV_A b_{\mathrm{s}}/(2\Omega)$. The induction equation gives the phase-evolution rate $\omega_{\mathrm{s}}\sim V_A |k_\parallel|u_{\mathrm{s}}/b_{\mathrm{s}}\sim V_A^2 k|k_\parallel|/(2\Omega)$. For injection-scale disturbances with the first finite parallel harmonic, $k\sim l_{\mathrm{inj}}^{-1}$ and $|k_\parallel|\sim L^{-1}$, the inverse frequency (the wave time, without a factor of $2\pi$) is
\begin{equation}
\tau_{\mathrm{s}}=\omega_{\mathrm{s}}^{-1}\sim\frac{2\Omega l_{\mathrm{inj}}L}{V_A^2}.
\label{eq:slowtime}
\end{equation}
We hypothesize that these long-lived disturbances determine the differential geometry and that $\tau_B\sim\tau_{\mathrm{s}}$. An inverse wave frequency is not by itself a magnetic decorrelation time: nonlinear evolution and diffusion may shorten the coherence, and phase evolution need not destroy a coherent structure. Under the hypothesis, Equation~\eqref{eq:coh_arrest} yields
\begin{equation}
V_{c,B}^{\mathrm{s}}\sim\frac{V_A^2}{2\Omega l_{\mathrm{inj}}}\ll V_A
\qquad (2\Omega l_{\mathrm{inj}}\gg V_A).
\label{eq:slowarrest}
\end{equation}
For geometry dominated instead by $|k_\parallel|\sim l_{\mathrm{inj}}^{-1}$, the inverse frequency is shorter by $N$ and the corresponding shear threshold is higher by $N$. If small-scale Alfv\'enic rather than magnetostrophic fluctuations control the geometry, the reduction of the arrest scale need not occur. Exactly planar magnetic fluctuations have no linear wave time. Without a measurement of $\tau_B$ and the inverse supply, Equation~\eqref{eq:slowarrest} is not a prediction of the saturation amplitude.

\paragraph{Fast kinetic branch.} In the same rapid-rotation limit, $\tau_{\mathrm{f}}=\omega_{\mathrm{f}}^{-1}\sim L/(2\Omega l_{\mathrm{inj}})$ at the first injection-scale harmonic. Expanding Equation~\eqref{eq:MC} gives
\begin{equation}
\omega_{\mathrm{f}}\simeq\omega_I+\frac{\omega_A^2}{\omega_I},\qquad
\frac{\omega_{\mathrm{f}}-\omega_I}{\omega_I}\simeq\mathrm{Le}^2.
\label{eq:fast_correction}
\end{equation}
The absolute frequency correction equals $\omega_{\mathrm{s}}$ (exactly for the ideal linear dispersion). The ratio of magnetic tension to the projected Coriolis force on a fast wave, and its magnetic energy fraction, are also of order $\mathrm{Le}^2$. For weak magnetic diffusion the fractional Ohmic energy decay rate of such a wave is of order $\eta k^2\mathrm{Le}^2$, where $\eta$ is magnetic diffusivity. A small frequency shift can still affect weak resonant transfers. For waves of characteristic size $l\sim k^{-1}$, the fractional correction is $(V_A/2\Omega l)^2$ and decreases by a factor $N^2$ from injection to box scale when $\mathrm{Le}\ll1$ at both. These estimates concern the wave's own magnetic perturbation, not Maxwell stresses from independent slow or planar magnetic fluctuations. Nor do they imply that fast waves directly feed an inverse cascade.

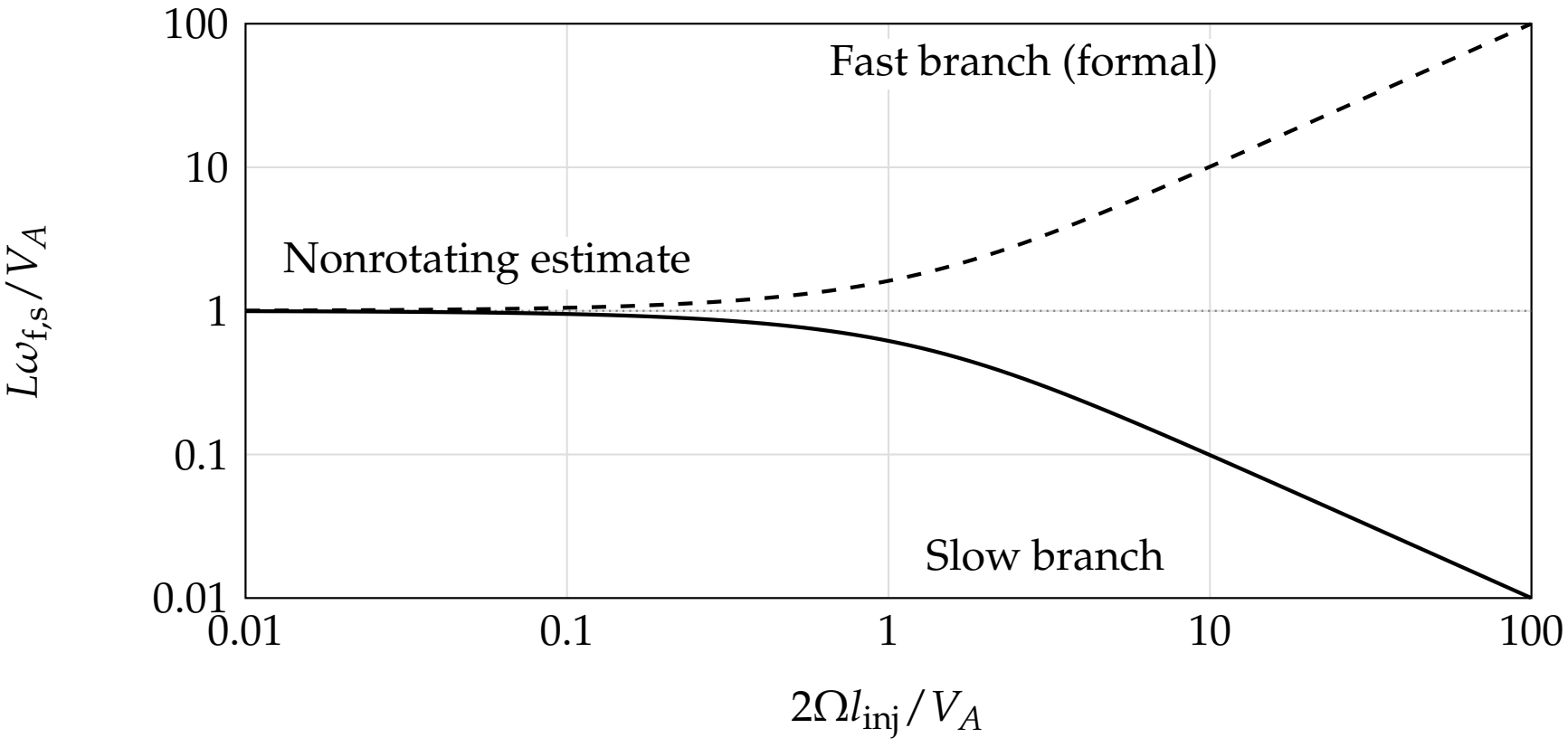
\begin{figure}[htbp]
\centering
\begin{tikzpicture}[x=2.35cm,y=1.05cm,font=\small]
\foreach \q/\lab in {-2/0.01,-1/0.1,0/1,1/10,2/100}{
\draw[gray!25] (-2,\q)--(2,\q);
\draw[gray!25] (\q,-2)--(\q,2);
\node[left] at (-2,\q) {\lab};
\node[below] at (\q,-2) {\lab};}
\draw[black] (-2,-2) rectangle (2,2);
\draw[gray,densely dotted] (-2,0)--(2,0);
\draw[thick,black] plot[domain=-2:2,samples=100] (\x,{-ln(sqrt(1+(10^(\x)/2)^2)+10^(\x)/2)/ln(10)});
\draw[thick,black,dashed] plot[domain=-2:2,samples=100] (\x,{ln(sqrt(1+(10^(\x)/2)^2)+10^(\x)/2)/ln(10)});
\node[anchor=west,fill=white,inner sep=1pt] at (.10,-1.70) {Slow branch};
\node[anchor=west,fill=white,inner sep=1pt] at (-.20,1.72) {Fast branch (formal)};
\node[anchor=west,fill=white,inner sep=1pt] at (-1.90,.33) {Nonrotating estimate};
\node[below] at (0,-2.52) {$2\Omega l_{\mathrm{inj}}/V_A$};
\node[rotate=90,above] at (-2.55,0) {$L\omega_{\mathrm{f,s}}/V_A$};
\end{tikzpicture}
\caption{Velocity scales $L\omega_{\mathrm{f,s}}$ from Equation~\eqref{eq:brancharrest}. The slow branch (solid) estimates self-arrest if it determines the feeding geometry and its coherence. At rapid rotation it also estimates competitive suppression for comparable projected shear (Section~\ref{sec:competitive}). The dashed fast branch is a formal comparison, not a predicted arrest velocity.}
\label{fig:branches}
\end{figure}

\paragraph{Transition to weak rotation.} To compare the rotational limits using the same injection-scale wave geometry, the full frequencies for the first finite parallel harmonic give the characteristic velocity scales
\begin{equation}
L\omega_{\mathrm{f,s}}\sim
\sqrt{V_A^2+\Omega^2l_{\mathrm{inj}}^2}\ \pm\Omega l_{\mathrm{inj}}.
\label{eq:brancharrest}
\end{equation}
Both velocity scales approach $V_A$ as $\Omega\to0$. At rapid rotation the slow estimate gives Equation~\eqref{eq:slowarrest}. The fast estimate $L\omega_{\mathrm{f}}\sim2\Omega l_{\mathrm{inj}}$ is a formal comparison, not a saturation law: magnetic perturbations may be too small to control feeding. Figure~\ref{fig:branches} compares these wave-based velocity scales.

\subsection{Competitive suppression of slow-branch feeding}
\label{sec:competitive}
The main new possibility arises when the two wave branches coexist and there is inverse kinetic transfer that depends on the slow-branch field geometry, together with a predominantly hydrodynamic inverse supply. The second supply can include directly forced planar motions and is not assumed to be a transfer from fast waves alone. Denote these feeding channels by $\mathrm{s}$ and $\mathrm{f}$, respectively. The subscripts on condensate velocities and inverse powers identify the associated supplies, not distinct eigenmodes at $k_\parallel=0$.

Let $V_{c,\mathrm{f}}$ be the characteristic velocity of a developing circulation fed mainly by the hydrodynamic-like supply. Its differential shear $S_{\mathrm{f}}\sim V_{c,\mathrm{f}}/L$ produces a relative angular change of the field directions in the slow-associated feeding region analogous to Equation~\eqref{eq:rot_angle},
\begin{equation}
\frac{\delta\theta_{\mathrm{f}}}{\sigma_{\theta,\Omega}}\sim\frac{V_{c,\mathrm{f}}\tau_B}{L}.
\label{eq:cross_angle}
\end{equation}
The same geometrical argument as for self-arrest applies, but the shear is generated by the competing circulation. We assume comparable shear effectiveness and appreciable spatial overlap, including the same projected-shear scaling as in self-arrest. A rigid rotation of both field directions or uniform translation does not contribute. For coherence determined by Equation~\eqref{eq:slowtime}, appreciable distortion occurs at
\begin{equation}
V_{c,\mathrm{f}}^{\mathrm{cross}}\sim\frac{L}{\tau_B}
\sim\frac{V_A^2}{2\Omega l_{\mathrm{inj}}}\sim V_{c,B}^{\mathrm{s}}.
\label{eq:cross_arrest}
\end{equation}
This is a conditional estimate for competitive arrest in rapid rotation. It marks the onset of substantial geometrical feedback, not necessarily the cessation of feeding. The slow-channel inverse flux must be sensitive to that geometry, as in the ApJ theory. Shorter intrinsic coherence or weaker projected shear raises the estimate. If viscosity or drag limits the dominant circulation below $V_{c,\mathrm{f}}^{\mathrm{cross}}$, this threshold is not reached. Rapidly oscillating fast waves alone need not generate persistent strain, and slow magnetic fluctuations can survive even when their associated kinetic feeding is reduced.

Let $\varepsilon_{\mathrm{f}}$ and $\varepsilon_{\mathrm{s}}$ be the inverse powers per unit mass delivered to distinct developing circulations before appreciable feedback, using the same mass normalization. For approximately constant powers, negligible losses and negligible initial condensate energies, $V_{c,\mathrm{f}}^2\sim2\varepsilon_{\mathrm{f}} t$ and $V_{c,\mathrm{s}}^2\sim2\varepsilon_{\mathrm{s}} t$. If both thresholds are comparable, the time for competitive feedback relative to isolated slow self-arrest is
\begin{equation}
\frac{t_{\mathrm{cross}}}{t_{\mathrm{self,s}}}\sim\frac{\varepsilon_{\mathrm{s}}}{\varepsilon_{\mathrm{f}}},\qquad
V_{c,\mathrm{s}}(t_{\mathrm{cross}})\sim
\frac{V_A^2}{2\Omega l_{\mathrm{inj}}}
\left(\frac{\varepsilon_{\mathrm{s}}}{\varepsilon_{\mathrm{f}}}\right)^{1/2}.
\label{eq:cross_growth}
\end{equation}
For $\varepsilon_{\mathrm{f}}\gg\varepsilon_{\mathrm{s}}$, the slow-associated circulation is still small when its feeding geometry changes. Preferential direct injection into the fast waves (Equation~\eqref{eq:branch_injection}) favors, but does not guarantee, this inverse-power imbalance. If both channels feed the same planar circulation, the two energies and growth times cannot be uniquely separated, but the shear criterion in Equation~\eqref{eq:cross_angle} still applies.

The pronounced asymmetry requires a finite field and sufficiently rapid rotation. As $V_A\to0$ at fixed $\Omega$, the formal threshold vanishes, but the slow branch loses its direct kinetic excitation and ceases to be a propagating magnetic wave in this limit. The assumed field geometry and wave-mediated feedback cannot be extrapolated to pure hydrodynamics. At weak rotation the branches become Alfv\'enic and their kinetic--magnetic asymmetry disappears (Section~\ref{sec:weakrotation}).

\subsection{Competition with rotational breakdown and condensate growth}
\label{sec:enhancement}
Comparing Equation~\eqref{eq:cross_arrest} with the hydrodynamic breakdown scale (Equation~\eqref{eq:rot_sat}) gives
\begin{equation}
\frac{V_{c,\mathrm{f}}^{\mathrm{cross}}}{V_{c,\Omega}}\sim
\frac{V_{c,B}^{\mathrm{s}}}{V_{c,\Omega}}\sim\frac{\mathrm{Le}_{\mathrm{inj}}^2}{N}.
\label{eq:limits}
\end{equation}
For illustration, at $N=10$ and $\mathrm{Le}_{\mathrm{inj}}=0.1$, the conditional feedback scale is $0.1V_A$, whereas the nominal hydrodynamic breakdown scale is $100V_A$. This separation is not evidence that either amplitude is attained. When $V_A\gtrsim2\Omega L$, magnetic tension changes the disturbances responsible for hydrodynamic breakdown and the latter scale cannot be used as an unmodified saturation law.

The hydrodynamic-like supply may survive suppression of the slow-associated supply. For a corresponding growing condensate, the characteristic ratio
\begin{equation}
\frac{V_{c,\Omega}}{V_A}\sim\frac{2\Omega L}{V_A}=\frac{N}{\mathrm{Le}_{\mathrm{inj}}}=\frac{NM_A}{\mathrm{Ro}}
\label{eq:enhancementratio}
\end{equation}
shows that the rotational limit can greatly exceed the nonrotating magnetic threshold. A substantial increase also requires continuing net feeding. If $\varepsilon_{\mathrm{inv}}(V_c)$ is the power per unit mass delivered to the condensate and $\varepsilon_{\mathrm{loss}}(V_c)$ the power removed, growth through the nonrotating characteristic velocity requires
\begin{equation}
\varepsilon_{\mathrm{inv}}(V_A)>\varepsilon_{\mathrm{loss}}(V_A).
\label{eq:increase}
\end{equation}
This is a local condition for continued growth at the threshold, not a guarantee of reaching it from smaller amplitudes. At a measured nonrotating amplitude $V_{c,0}$ use $V_{c,0}$ instead of $V_A$. If viscosity is the dominant loss, Equation~\eqref{eq:viscous} gives the condition $\varepsilon_{\mathrm{inv}}>\nu V_A^2/L^2$ at that scale. Other losses, including magnetic stresses generated by slow or planar fluctuations, can prevent further growth. Equation~\eqref{eq:enhancementratio} is thus not a universal amplification factor.

\subsection{Implications for opposite circulations}
\label{sec:vortex_competition}
The competitive-arrest criterion does not require a correspondence between wave polarization and vortex sign. If the feeding channels preferentially support opposite circulations, it gives a mechanism for preventing a comparable slow-associated vortex from developing before hydrodynamic anticyclonic instability.

Even without magnetic effects, overlapping eddies with speeds $v_1(l)\gg v_2(l)$ can deform the weaker population faster than its turnover rate, provided the stronger eddies produce strain. Opposite signs need not merge and can form a moving dipole. The proposed magnetic effect differs from direct deformation of already formed vortices: it can act earlier by reducing their inverse supply. It does not eliminate compensating relative vorticity in the periodic domain.

\section{Discussion}
\label{sec:discussion}
\subsection{Comparison of cascade scalings and transitions}
Let $E_\perp(k_\perp)$ denote a one-dimensional perpendicular energy spectrum (integrated over parallel wavenumber). A developed inverse cascade of horizontal planar velocity has the hydrodynamic spectrum $E_\perp(k_\perp)\propto k_\perp^{-5/3}$. The condensate is the accumulation at the lowest wavenumbers, not this power law. Weak anisotropic inertial-wave turbulence has a two-variable spectral density $E(k_\perp,k_\parallel)\propto k_\perp^{-5/2}|k_\parallel|^{-1/2}$ away from the zero-frequency plane \citep{Galtier2003}. Rotation becomes less important below the nominal Zeman scale $l_Z\sim[\varepsilon/(2\Omega)^3]^{1/2}$, where $\varepsilon$ is the forward energy flux per unit mass. Isotropic turbulence may be recovered below $l_Z$ if there is sufficient inertial range \citep{MininniRosenbergPouquet2012}.

Weak balanced Alfv\'enic turbulence has $E_\perp(k_\perp)\propto k_\perp^{-2}$ \citep{LV99,GaltierEtAl2000}. For isotropic sub-Alfv\'enic injection, the strong cascade transition occurs near $l_{\mathrm{trans}}\sim l_{\mathrm{inj}}M_{A,\mathrm w}^2$ if the cascade develops \citep{BeresnyakLazarian2019}. The strong cascade remains anisotropic, with $E_\perp\propto k_\perp^{-5/3}$ \cite{GoldreichSridhar1995} and the anisotropy $l_{\parallel,\mathrm A}\propto l_\perp^{2/3}$, where the parallel and perpendicular lengths in this Alfv\'enic relation are measured relative to the local field \citep{LV99,ChoVishniac2000}.

In aligned rotating MHD, the scale $l_\Omega^B$ from Equation~\eqref{eq:le} instead separates inertial/magnetostrophic from Alfv\'enic dispersion. At fixed $k_\parallel$, $\omega_I$ decreases with $k_\perp$ whereas $\omega_A$ is independent of it. In the corresponding decoupled weak-wave limit, the leading fast kinetic and slow magnetic energy densities have a $k_\perp^{-5/2}$ dependence at fixed $k_\parallel$ \citep{Galtier2014,BellNazarenko2019}. For strong anisotropic turbulence, \citet{NazarenkoSchekochihin2011} obtained critical balance for rotating hydrodynamics by equating the eddy turnover rate and inertial-wave frequency, $v_l/l_\perp\sim 2\Omega l_\perp/l_\parallel$. A constant forward kinetic-energy flux $\varepsilon$ gives $v_l\sim(\varepsilon l_\perp)^{1/3}$ and hence
\begin{equation}
l_{\parallel,\mathrm{f}}\sim2\Omega\varepsilon^{-1/3}l_\perp^{5/3},
\qquad
l_{\parallel,\mathrm{A}}\sim V_A\varepsilon^{-1/3}l_\perp^{2/3},
\label{eq:cbcompare}
\end{equation}
where the first relation uses lengths relative to the rotation axis, and the second is the GS95 comparison using lengths relative to the local magnetic field. The flux $\varepsilon$ in each relation denotes the forward energy flux of the respective cascade, not the inverse kinetic power. In the two decoupled rotational branches, \citet{BellNazarenko2019} proposed perpendicular kinetic and magnetic spectra proportional to $k_\perp^{-5/3}$ and $k_\perp^{-7/3}$, respectively, with slow-branch anisotropy $l_{\parallel,\mathrm{s}}\propto l_\perp^{1/3}$. Unlike Alfv\'enic and magnetostrophic turbulence, strong inertial-wave turbulence becomes less anisotropic toward smaller scales. These are forward-cascade scalings, not predictions for the exactly planar condensate. In particular, applying the LC26 Alfv\'enic wandering law throughout the magnetostrophic range is not justified. The inverse cascade of hybrid helicity may also carry magnetic energy to large scales \citep{MenuEtAl2019}, even when slow-associated kinetic supply is suppressed.

Table~\ref{tab:comparison} compares the nonrotating magnetic and rotating hydrodynamic limits. The combined system permits the conditional competitive feedback described by Equation~\eqref{eq:cross_arrest}. Rotation does no work, whereas ideal magnetic tension exchanges kinetic and magnetic energy. A reduction of feeding is distinct from the return of stored kinetic energy to forward cascades.

\begin{table}[htbp]
\caption{Comparison of velocity condensation in the two limiting systems. The crossover estimates apply under the stated injection and wave assumptions.}
\label{tab:comparison}\centering\small
\begin{tabularx}{\textwidth}{>{\raggedright\arraybackslash}p{0.24\textwidth} >{\raggedright\arraybackslash}X >{\raggedright\arraybackslash}X}
\toprule
Property & Rotating hydrodynamics & Sub-Alfv\'enic MHD \\
\midrule
Reference direction & Imposed rotation axis & Scale-dependent local field \\
Inverse-transfer sector & Axis-independent horizontal velocity & Predominantly kinetic local Q2D motions \\
Finite-box nonlinear crossover & $N \mathrm{Ro}_{\mathrm w}^2\sim1$ & $N M_{A,\mathrm w}^2\sim1$ \\
Forward cascade & Weak inertial waves, possible isotropy below $l_Z$ & Weak Alfv\'enic, then strong anisotropic MHD \\
Condensate feedback & Absolute vorticity and shear & Change of cross-scale field geometry \\
Nonlinear limitation & $V_c\sim2\Omega L$ if 3D breakdown operates & $V_c\sim V_A$ if geometrical arrest operates \\
Preferred circulation & Cyclonic in rotating-condensate regime & No sign imposed by a uniform field alone \\
Further losses & Viscosity, drag, 3D transfer & Viscosity, drag, MHD transfer \\
\bottomrule
\end{tabularx}
\end{table}

\subsection{Energy partition: comparison with non-rotating case}
In the nonrotating theory \citep{LazarianCho2026}, the predominantly kinetic condensate adds to an approximately Alfv\'enic 3D turbulent background. Let $b_{\mathrm{3D}}$ and $v_{\mathrm{3D}}$ be the rms magnetic and kinetic velocities of the separated 3D component. If $b_{\mathrm{3D}}\sim v_{\mathrm{3D}}$ and magnetic energy in the condensate is negligible, the magnetic-to-kinetic energy ratio is
\begin{equation}
\frac{E_B}{E_K}\sim
\frac{M_{A,\mathrm{3D}}^2}{(V_c/V_A)^2+M_{A,\mathrm{3D}}^2},\qquad
M_{A,\mathrm{3D}}=\frac{v_{\mathrm{3D}}}{V_A}.
\label{eq:energy}
\end{equation}
Here $E_B$ and $E_K$ are magnetic perturbation and kinetic energies per unit mass. The imposed mean field is excluded from $E_B$. The decomposition assumes the 3D background and the condensate can be separated in energy. When the condensate dominates and $V_c/V_A$ is approximately constant the ratio decreases quadratically with $M_{A,\mathrm{3D}}$, consistent with the numerical trends reported in Ref.~\citep{ChoLazarian2026}. In rotating MHD the assumed equality $b_{\mathrm{3D}}\sim v_{\mathrm{3D}}$ need not hold. Both energies and the condensate velocity must be measured independently. In particular, a large kinetic condensate does not establish that slow magnetic fluctuations have disappeared.

\subsection{Super-Alfv\'enic condensates and implications for dynamos}
\label{sec:dynamo}
The selective magnetic suppression of competing inverse transfers suggests an interesting regime for dynamo action. Even when the injection-scale MHD turbulence is already sub-Alfv\'enic, with $M_A\ll1$, the circulation associated with the fast branch may grow to super-Alfv\'enic velocities. If rotation dominates the wave dynamics at injection and the predominantly hydrodynamic inverse supply survives, a possible hierarchy is
\begin{equation}
v_{\mathrm{inj}}\ll V_A\ll V_{c,\mathrm{f}}\ll 2\Omega L .
\label{eq:dynamo_hierarchy}
\end{equation}
Here the upper inequality describes a rotation-dominated condensate that has not yet reached the nominal hydrodynamic breakdown scale. The distinction between the injection-scale and condensate Alfv\'enic Mach numbers is essential: $M_A=v_{\mathrm{inj}}/V_A\ll1$ but $V_{c,\mathrm{f}}/V_A\gg1$, and the total flow is not sub-Alfv\'enic in this regime. The comparison is with the Alfv\'en speed of the imposed field, not necessarily that of the total field after dynamo amplification. The small magnetic correction to the finite-parallel fast waves and the weak direct kinetic excitation of the slow branch favor this hierarchy, but do not ensure it. Magnetic stresses from other modes or losses of inverse feeding may still limit the condensate.

In a developing dynamo, an increasing magnetic field may therefore reorganize the inverse kinetic transfer rather than simply quench the large-scale flow. It can preferentially reduce the slow-associated supply while leaving a strong, rotation-dominated circulation capable of participating in further magnetic-field generation. This differs from the nonrotating LC26 picture, in which magnetic feedback reduces the feeding of the condensate near $V_A$. The possibility is particularly interesting when the surviving circulation carries kinetic helicity. In the rapid-rotation wave limit, kinetic helicity is associated predominantly with the inertial branch and magnetic helicity with the magnetostrophic branch \citep{Galtier2014}. A strictly horizontal planar circulation has zero kinetic helicity, however. For a periodic axis-independent flow with axial velocity $u_z$ and axial vorticity $\zeta=\hat{\bm z}\cdot(\nabla\times\bm u)$, its volume-averaged kinetic helicity is
\begin{equation}
H_K=\langle\bm u\cdot(\nabla\times\bm u)\rangle
=2\langle u_z\zeta\rangle .
\label{eq:condhelicity}
\end{equation}
Selective suppression of one of two circulation populations with opposite helicities could reduce their cancellation. This requires correlated axial motions and a helicity imbalance, neither of which follows from unequal vortex strengths alone. Rotation and an aligned magnetic field do not select a mean kinetic-helicity sign in a reflection-symmetric ensemble. Helical driving, stratification, boundaries or spontaneous symmetry breaking can provide such an asymmetry.

Large-scale vortices are known to assist magnetic-field generation in rotating convection \citep{GuervillyEtAl2015,GuervillyEtAl2017}. The latter study also found magnetic suppression of the vortices. In mechanically driven rotating turbulence, \citet{SeshasayananEtAl2017} found a substantially reduced threshold for nonhelical dynamo action associated with large-scale condensation and reduced turbulent fluctuations. The additional possibility proposed here is that a growing field selectively suppresses one inverse feeding channel without arresting the other at the Alfv\'en speed. Whether the surviving super-Alfv\'enic circulation amplifies the field requires a separate induction and saturation study. An exactly planar, axis-independent velocity cannot stretch a strictly uniform axial field by itself. Coupling to magnetic fluctuations, axial structure or three-dimensional turbulence is needed for sustained induction. A dynamo calculation should follow the two velocity amplitudes, the magnetic-field growth and the kinetic helicity as functions of time. The proposed regime may be relevant to planetary and astrophysical dynamos.

\subsection{Scope and numerical tests}
We consider an aligned field in a finite periodic domain. Open boundaries permit wave escape and misalignment can qualitatively alter inverse transfer \citep{BenavidesEtAl2022}. No new simulations are presented here. Tests should vary $\Omega$ at fixed $N$, measuring the LC26 field-angle dispersion, coherence time and inverse flux through the three regimes.

A direct test of competitive arrest is to establish a slow-wave population, then impose a differential planar circulation of variable amplitude. At fixed $V_A$ and $\Omega$, measure the inverse kinetic flux as the imposed shear crosses $1/\tau_B$. Compare runs with and without added shear and with a hydrodynamic control. Varying $V_A$ at fixed $\Omega$ tests whether the conditional quadratic estimate in Equation~\eqref{eq:cross_arrest} applies in rapid rotation. Measure the differential field-angle dispersion, its coherence time, and the slow magnetic energy. Reduced kinetic feeding while magnetic fluctuations persist would distinguish competitive arrest from suppression of the waves, and signed axial vorticity together with the forward flux can distinguish it from rotational breakdown.

\subsection{Fourier-space versus real-space driving: relevance to laboratory experiments}
\label{sec:realspace}
The companion ApJ simulations \citep{ChoLazarian2026} used isotropic Fourier-shell velocity forcing, which directly supplies energy to global $k_\parallel=0$ horizontal motions at the injection scale. Excluding these motions from the forcing suppressed the inverse transfer in a reference run. This result establishes the importance of a long-parallel-coherence supply for the forcing employed in those simulations, not a universal requirement for Fourier-space driving. Real-space forcing can also populate the Q2D velocity component, as discussed in Section V.6 of \citet{ChoLazarian2026} and Appendix A of LC26 \citep{LazarianCho2026}.

Consider a container of height $H$ along the imposed field and rotation axis. Let $f_{\mathrm{rms}}$ denote the rms horizontal force per unit mass and $l_{f,\parallel}$ its parallel correlation length. For statistically independent, equal-strength forcing elements distributed throughout the height, the rms vertically averaged force is
\begin{equation}
f_{\mathrm{2D}}\sim f_{\mathrm{rms}}
\left(\frac{l_{f,\parallel}}{H}\right)^{1/2}
\quad (l_{f,\parallel}\ll H).
\label{eq:realspace_force}
\end{equation}
Thus localized forcing need not have zero projection onto nearly planar motions. For isotropic forcing in a cubic container, $l_{f,\parallel}\sim l_{\mathrm{inj}}$ and $H=L$. If $N=10$, the vertically averaged component contains about $10\%$ of the force variance. This number is not the fraction of injected kinetic power, which depends on the correlation of force and velocity. Vertically coherent driving with $l_{f,\parallel}\sim H$, but a small horizontal injection scale, avoids much of this cancellation and can directly supply strong Q2D motions. Nonlinear transfer provides another possible source. Rapid rotation may further promote columnar motions even when the driving is localized in three dimensions. The corresponding inverse power must be established experimentally.

A relevant precedent is the mercury-layer experiment of \citet{Sommeria1986}, in which electrical forcing produced an array of 36 alternating vortices. Inverse transfer was observed, with large-scale energy limited by either Hartmann friction or the container size. This demonstrates the viability of real-space forcing of an inverse cascade, but does not demonstrate the magnetic-coherence arrest mechanism of LC26 or its rotating extension. The liquid-metal regime with strong magnetic diffusion must be distinguished from the regime supporting long-lived magneto-Coriolis waves.

Experiments should compare localized and axially coherent stirring at the same horizontal injection scale and measured input power, without directly forcing the condensate scale. Helical or frequency-dependent driving can test the branch competition (Section~\ref{sec:branch_forcing}).

\subsection{Liquid-metal experiments: confinement and magnetic diffusion}
\label{sec:liquidmetal}
Closed containers can provide finite perpendicular and parallel scales analogous to periodic simulation domains, although their boundaries differ dynamically from periodic ones. Liquid-metal studies demonstrate how an imposed field promotes nearly 2D flow \citep{SommeriaMoreau1982,PotheratKlein2014}.

A rotating container with aligned imposed field and small-scale driving provides a possible test. With horizontal size $L$ and height $H$, the smallest finite parallel wavenumber is of order $H^{-1}$, depending on boundary conditions. For the first finite parallel harmonic, $|k_\parallel|\sim H^{-1}$, while the horizontal shear scale remains $L$. Consequently the wave-based feedback velocity $L\omega_{\mathrm{f,s}}$ in Equation~\eqref{eq:brancharrest} is multiplied by $L/H$ in this geometry, provided $k_\perp\sim l_{\mathrm{inj}}^{-1}$ still dominates $k$ and the same projected-shear and coherence assumptions apply. Hartmann and Ekman layers exert additional drag, and wall conductivity affects the electrical response. Measure the velocity decay rate $\gamma_{\mathrm{wall}}$ of a previously established circulation. Wall drag alone gives $V_c\sim(\varepsilon_{\mathrm{inv}}/\gamma_{\mathrm{wall}})^{1/2}$ if the inverse cascade reaches the container scale.

Liquid metals typically have large magnetic diffusivity $\eta$. For low magnetic Reynolds number $\mathrm{Rm}=v_{\mathrm{inj}}l_{\mathrm{inj}}/\eta\ll1$ and $\eta k^2$ large compared with the frequency of interest, the induced magnetic perturbation adjusts rapidly. In a homogeneous bulk, $\bm b\simeq i V_A k_\parallel\bm u/(\eta k^2)$, and the Joule velocity damping rate is of order $V_A^2 k_\parallel^2/(\eta k^2)$. Such damping favors quasi-two-dimensional flow but does not realize long-lived magnetic geometry.

To test the wave-mediated mechanism directly, for $H\sim L$ and rapid rotation the magnetic diffusion time of the first finite parallel injection-scale harmonic must satisfy
\begin{equation}
\frac{l_{\mathrm{inj}}^2}{\eta}\gtrsim\tau_{\mathrm{s}}\sim\frac{2\Omega l_{\mathrm{inj}}L}{V_A^2},
\label{eq:liquiddiffusion}
\end{equation}
or, in terms of the injection-scale Lundquist number $S_{\mathrm{inj}}=V_A l_{\mathrm{inj}}/\eta$,
\begin{equation}
S_{\mathrm{inj}}\gtrsim \frac{N}{\mathrm{Le}_{\mathrm{inj}}}.
\label{eq:liquidS}
\end{equation}
Weak diffusion requires $S_{\mathrm{inj}}\gg N/\mathrm{Le}_{\mathrm{inj}}$. Nonlinear decorrelation must also be sufficiently slow for the wave time to control the magnetic coherence. This condition concerns the wave-mediated mechanism, not the inductionless inverse cascade. Nornberg et al. \citep{NornbergEtAl2010} detected fast and slow magneto-Coriolis waves in a liquid-metal Taylor--Couette experiment, with damping of the slow wave. High-conductivity liquid-metal facilities are therefore of interest, although realizing the demanding coherence condition requires assessment of the available parameters.

The numerical test above suggests a laboratory counterpart: vary rotation, field, and a separately driven differential circulation, measure the horizontal kinetic spectrum and magnetic coherence, and account for wall drag. Runs without rotation or field provide controls. With electromagnetic stirring, measure the partition of kinetic and magnetic input power rather than assuming it matches mechanical forcing.

\section{Conclusions}
\begin{enumerate}
\item Rotating hydrodynamics and strong-guide-field MHD can support inverse kinetic transfer. In hydrodynamics, rotational instability can limit condensates near $2\Omega L$, whereas the nonrotating ApJ theory \citep{LazarianCho2026} gives a magnetic feedback velocity of order $V_A$. The companion simulations \citep{ChoLazarian2026} demonstrate the importance of the scale ratio $N=L/l_{\mathrm{inj}}$ and long-parallel-coherence driving.
\item For $2\Omega L\ll V_A$, the LC26 regime is recovered if the magnetic geometry and nonlinear supply are approximately unchanged. The corresponding conditional feedback velocities have corrections of order $\pm\Omega l$, where $l$ is the scale controlling magnetic coherence.
\item The intermediate regime $2\Omega l_{\mathrm{inj}}\ll V_A\ll2\Omega L$ is particularly favorable for studying rotation without a radical change of injection-scale Alfv\'enic turbulence. Rotation changes box-scale dynamics and may modify weak-wave transfer even at injection. The LC26 feedback scale remains a useful reference if the cross-scale magnetic geometry and its coherence are preserved.
\item In rapid rotation the fast wave branch is predominantly kinetic and the slow branch predominantly magnetic. Their different forward-cascade scalings imply that nonrotating magnetic wandering cannot be assumed for the slow branch. If slow injection-scale waves at the first finite parallel harmonic control the magnetic coherence and the LC26 projected-shear argument applies, the characteristic self-arrest and competitive suppression velocities are of order $V_A^2/(2\Omega l_{\mathrm{inj}})$. A predominantly hydrodynamic circulation can then reduce the competing kinetic supply well before rotational breakdown, without necessarily suppressing the slow magnetic fluctuations themselves.
\item If sufficient hydrodynamic-like inverse supply survives, a super-Alfv\'enic, rotation-dominated condensate may coexist with sub-Alfv\'enic injection-scale turbulence. Possible consequences for helicity and dynamo saturation motivate further study. Periodic simulations with varying rotation and controlled real-space driving in liquid metals can distinguish the geometry, coherence and feeding mechanisms, provided magnetic diffusion and wall losses are accounted for.
\end{enumerate}

\funding{This research was supported by NSF grant AST 2307840 and NASA grant 80NSSC25K0067.}
\dataavailability{No new simulation data were generated or analyzed in this theoretical study. Numerical comparisons refer to results reported in Refs.~\citep{ChoLazarian2026,LazarianCho2026}.}
\acknowledgments{Discussions with Jungyeon Cho were helpful.}
\conflictsofinterest{A conflict-of-interest declaration is to be confirmed by the author before submission.}
\reftitle{References}
\bibliography{references}

@article{Kraichnan1967,
 author={Kraichnan, Robert H.}, title={Inertial Ranges in Two-Dimensional Turbulence}, journal={Phys. Fluids}, year={1967}, volume={10}, pages={1417--1423}, doi={10.1063/1.1762301}
}

@article{SmithWaleffe1999,
 author={Smith, Leslie M. and Waleffe, Fabian}, title={Transfer of energy to two-dimensional large scales in forced, rotating three-dimensional turbulence}, journal={Phys. Fluids}, year={1999}, volume={11}, pages={1608--1622}, doi={10.1063/1.870022}
}

@article{ChenEtAl2005,
 author={Chen, Q. and Chen, S. and Eyink, G. L. and Holm, D. D.}, title={Resonant interactions in rotating homogeneous three-dimensional turbulence}, journal={J. Fluid Mech.}, year={2005}, volume={542}, pages={139--164}, doi={10.1017/S0022112005006324}
}

@article{GodeferdMoisy2015,
 author={Godeferd, Fabien S. and Moisy, Fr{\'e}d{\'e}ric}, title={Structure and Dynamics of Rotating Turbulence: A Review of Recent Experimental and Numerical Results}, journal={Appl. Mech. Rev.}, year={2015}, volume={67}, pages={030802}, doi={10.1115/1.4029006}
}

@article{SeshasayananAlexakis2018,
 author={Seshasayanan, Kannabiran and Alexakis, Alexandros}, title={Condensates in rotating turbulent flows}, journal={J. Fluid Mech.}, year={2018}, volume={841}, pages={434--462}, doi={10.1017/jfm.2018.106}
}

@article{Alexakis2011,
 author={Alexakis, Alexandros}, title={Two-dimensional behavior of three-dimensional magnetohydrodynamic flow with a strong guiding field}, journal={Phys. Rev. E}, year={2011}, volume={84}, pages={056330}, doi={10.1103/PhysRevE.84.056330}
}

@article{ChoLazarian2026,
 author={Cho, J. and Lazarian, A.}, title={Inverse Kinetic-Energy Cascade in Periodic, Velocity-driven Weak Magnetohydrodynamic Turbulence}, journal={Astrophys. J.}, year={2026}, note={Accepted for publication, arXiv:2612.27571}, url={https://arxiv.org/abs/2612.27571}
}

@article{LazarianCho2026,
 author={Lazarian, A. and Cho, J.}, title={Velocity Condensation in Periodic Sub-Alfv{\'e}nic Turbulence}, journal={Astrophys. J.}, year={2026}, note={Accepted for publication, arXiv:2612.27583}, url={https://arxiv.org/abs/2612.27583}
}

@article{Galtier2014,
 author={Galtier, S{\'e}bastien}, title={Weak turbulence theory for rotating magnetohydrodynamics and planetary flows}, journal={J. Fluid Mech.}, year={2014}, volume={757}, pages={114--154}, doi={10.1017/jfm.2014.490}
}

@article{Galtier2003,
 author={Galtier, S.}, title={Weak inertial-wave turbulence theory}, journal={Phys. Rev. E}, year={2003}, volume={68}, pages={015301}, doi={10.1103/PhysRevE.68.015301}
}

@article{MininniRosenbergPouquet2012,
 author={Mininni, P. D. and Rosenberg, D. and Pouquet, A.}, title={Isotropization at small scales of rotating helically driven turbulence}, journal={J. Fluid Mech.}, year={2012}, volume={699}, pages={263--279}, doi={10.1017/jfm.2012.99}
}

@article{GaltierEtAl2000,
 author={Galtier, S. and Nazarenko, S. V. and Newell, A. C. and Pouquet, A.}, title={A weak turbulence theory for incompressible magnetohydrodynamics}, journal={J. Plasma Phys.}, year={2000}, volume={63}, pages={447--488}, doi={10.1017/S0022377899008284}
}

@book{BeresnyakLazarian2019,
 author={Beresnyak, A. and Lazarian, A.}, title={Turbulence in Magnetohydrodynamics}, publisher={De Gruyter}, address={Berlin and Boston}, year={2019}, doi={10.1515/9783110263282}
}

@article{GoldreichSridhar1995,
 author={Goldreich, P. and Sridhar, S.}, title={Toward a Theory of Interstellar Turbulence. II. Strong Alfv{\'e}nic Turbulence}, journal={Astrophys. J.}, year={1995}, volume={438}, pages={763--775}, doi={10.1086/175121}
}

@article{ChoVishniac2000,
 author={Cho, J. and Vishniac, E. T.}, title={The Anisotropy of Magnetohydrodynamic Alfv{\'e}nic Turbulence}, journal={Astrophys. J.}, year={2000}, volume={539}, pages={273--282}, doi={10.1086/309213}
}

@article{BenavidesEtAl2022,
 author={Benavides, S. J. and Burns, K. J. and Gallet, B. and Cho, J. Y-K. and Flierl, G. R.}, title={Inverse cascade suppression and shear-layer formation in magnetohydrodynamic turbulence subject to a guide field and misaligned rotation}, journal={J. Fluid Mech.}, year={2022}, volume={935}, doi={10.1017/jfm.2021.968}
}

@article{Sommeria1986,
 author={Sommeria, J.}, title={Experimental study of the two-dimensional inverse energy cascade in a square box}, journal={J. Fluid Mech.}, year={1986}, volume={170}, pages={139--168}, doi={10.1017/S0022112086000836}
}

@article{SommeriaMoreau1982,
 author={Sommeria, J. and Moreau, R.}, title={Why, how, and when, {MHD} turbulence becomes two-dimensional}, journal={J. Fluid Mech.}, year={1982}, volume={118}, pages={507--518}, doi={10.1017/S0022112082001177}
}

@article{PotheratKlein2014,
 author={Poth{\'e}rat, A. and Klein, R.}, title={Why, how and when {MHD} turbulence at low {$Rm$} becomes three-dimensional}, journal={J. Fluid Mech.}, year={2014}, volume={761}, pages={168--205}, doi={10.1017/jfm.2014.620}
}

@article{NornbergEtAl2010,
 author={Nornberg, M. D. and Ji, H. and Schartman, E. and Roach, A. and Goodman, J.}, title={Observation of magnetocoriolis waves in a liquid metal Taylor-Couette experiment}, journal={Phys. Rev. Lett.}, year={2010}, volume={104}, pages={074501}, doi={10.1103/PhysRevLett.104.074501}
}

@article{BartelloEtAl1994,
 author={Bartello, Peter and M{\'e}tais, Olivier and Lesieur, Marcel},
 title={Coherent structures in rotating three-dimensional turbulence},
 journal={J. Fluid Mech.}, year={1994}, volume={273}, pages={1--29}
}

@article{Alexakis2015,
 author={Alexakis, Alexandros}, title={Rotating Taylor--Green flow},
 journal={J. Fluid Mech.}, year={2015}, volume={769}, pages={46--78}, doi={10.1017/jfm.2015.82}
}

@article{BellNazarenko2019,
 author={Bell, N. K. and Nazarenko, S. V.}, title={Rotating magnetohydrodynamic turbulence},
 journal={J. Phys. A: Math. Theor.}, year={2019}, volume={52}, pages={445501}, doi={10.1088/1751-8121/ab44fb}
}

@article{MenuEtAl2019,
 author={Menu, M. D. and Galtier, S. and Petitdemange, L.},
 title={Inverse cascade of hybrid helicity in {$B\Omega$}-{MHD} turbulence},
 journal={Phys. Rev. Fluids}, year={2019}, volume={4}, pages={073701}, doi={10.1103/PhysRevFluids.4.073701}
}

@article{LV99,
 author={Lazarian, A. and Vishniac, E. T.}, title={Reconnection in a Weakly Stochastic Field}, journal={Astrophys. J.}, year={1999}, volume={517}, pages={700--718}, doi={10.1086/307233}
}

@article{GuervillyEtAl2015,
 author={Guervilly, C. and Hughes, D. W. and Jones, C. A.},
 title={Generation of magnetic fields by large-scale vortices in rotating convection},
 journal={Phys. Rev. E}, year={2015}, volume={91}, pages={041001}, doi={10.1103/PhysRevE.91.041001}
}

@article{GuervillyEtAl2017,
 author={Guervilly, C. and Hughes, D. W. and Jones, C. A.},
 title={Large-scale-vortex dynamos in planar rotating convection},
 journal={J. Fluid Mech.}, year={2017}, volume={815}, pages={333--360}, doi={10.1017/jfm.2017.56}
}

@article{SeshasayananEtAl2017,
 author={Seshasayanan, K. and Dallas, V. and Alexakis, A.},
 title={The onset of turbulent rotating dynamos at the low magnetic {Prandtl} number limit},
 journal={J. Fluid Mech.}, year={2017}, volume={822}, pages={R3}, doi={10.1017/jfm.2017.324}
}

@article{NazarenkoSchekochihin2011,
 author={Nazarenko, S. V. and Schekochihin, A. A.},
 title={Critical balance in magnetohydrodynamic, rotating and stratified turbulence: towards a universal scaling conjecture},
 journal={J. Fluid Mech.}, year={2011}, volume={677}, pages={134--153}, doi={10.1017/S002211201100067X}
}
\end{document}